\documentclass[a4paper,11pt]{article}
\pdfoutput=1 
\usepackage{units}
\usepackage{graphicx}
\usepackage{subcaption}

\usepackage{jinstpub} 
\notoc

\title{\boldmath How bPOL12V nearly destroyed the ITk Strip detector}

\author[a]{Dennis Sperlich,\note{Corresponding author.}}

\affiliation[a]{University of Siegen,\\ Adolf-Reichwein-Straße 2a, 57076 Siegen, Germany}

\emailAdd{dennis.sperlich@cern.ch}

\abstract{The ATLAS Phase‑2 silicon‑strip tracker will power its modules with a point‑of‑load DC‑DC converter (bPOL12V) mounted directly on the sensor. Irradiation tests (50 Mrad) revealed a radiation‑induced defect that drastically shortens the safe standby time of the ASIC during cold operation. In power‑down mode the defect appears after only 10–120 min, destroying the chip. Without mitigation, \unit[>80]{\%} of the detector would be lost under normal HL‑LHC conditions. A simple change of the operating sequence, avoiding the critical standby stress, reduces the failure rate to negligible levels. This case highlights that comprehensive test coverage (radiation + cold + stacked stress) is essential in high‑radiation experiments.}


\collaboration[c]{on behalf of ATLAS ITk collaboration}

\proceeding{TWEPP26 Topical Workshop on Electronics for Particle Physics\\
  September 2026\\
  Castelldefels, Barcelona, Spain}

\begin{document}
\maketitle
\flushbottom
\newpage
\section{Power Chain Overview}
\label{sec:powerchain}

\begin{figure}[h]
  \centering
  \includegraphics[width=0.7\textwidth]{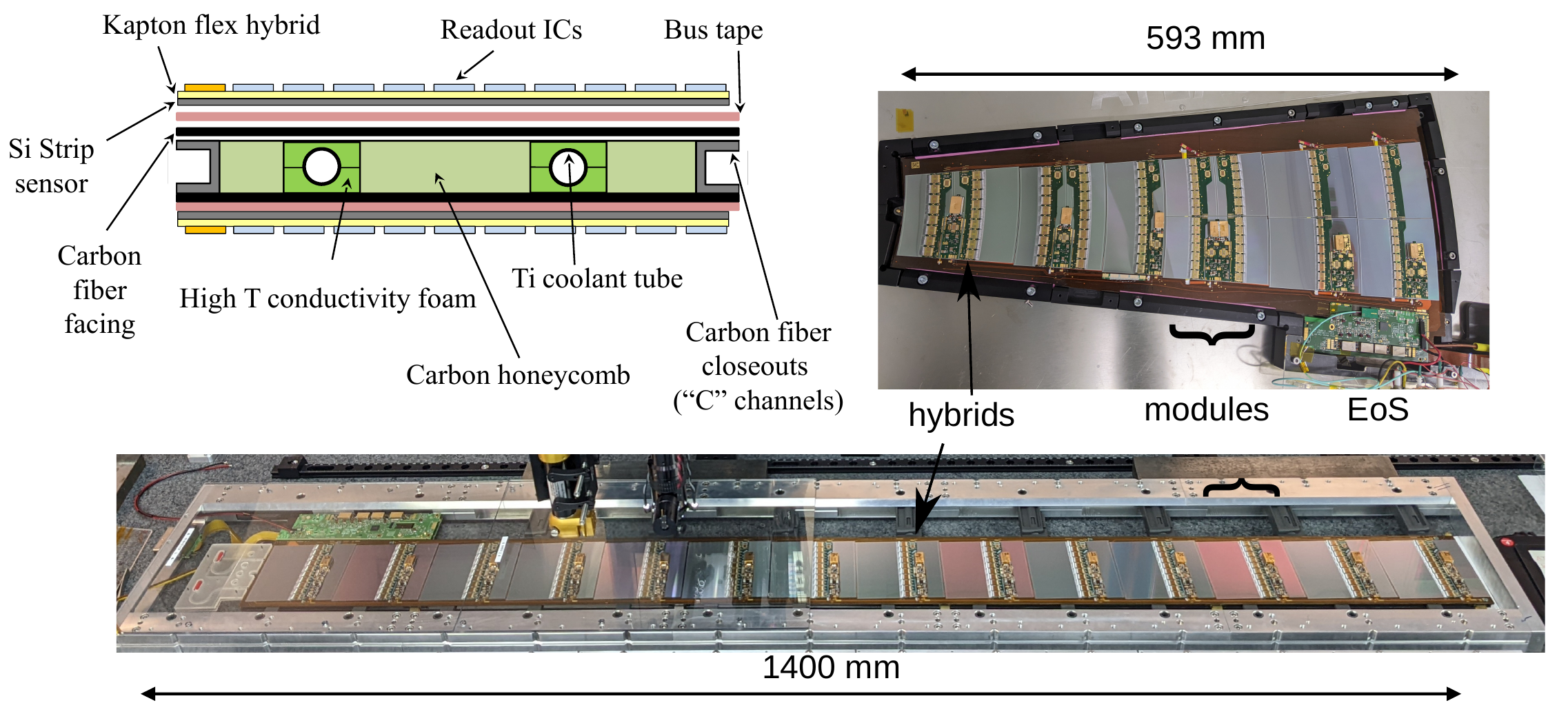}
  \caption{Schematic overview and photographs of ITk Strip petal and stave, highlighting the different components.}
  \label{fig:petalstave}
\end{figure}

\begin{figure}[h]
  \centering
  \includegraphics[width=0.7\textwidth]{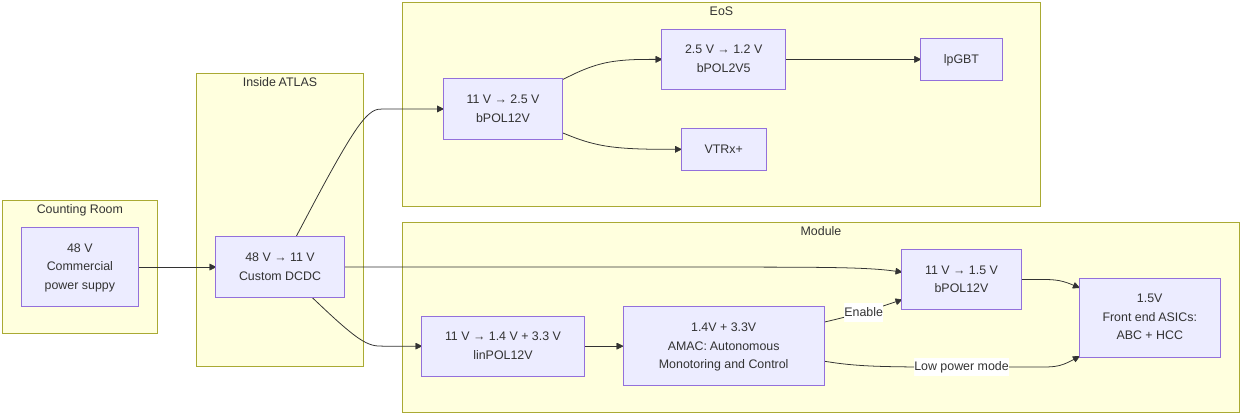}
  \caption{Schematic overview of the original powering chain designed for the ATLAS ITk strip detector.}
  \label{fig:powerflow}
\end{figure}

The ATLAS ITk Strip detector \cite{ITkStripTDR} forms the outer tracking layer for the High-Luminosity LHC. As shown in Figure \ref{fig:petalstave}, it utilizes silicon strip sensors with readout electronics on one side and an integrated carbon-fiber support structure on the other, providing evaporative $\mathrm{CO}_2$ cooling and service routing. The readout electronics comprise the ABCStar front-end, the HCCStar data aggregator, and the AMACStar monitor and control ASIC. Sensor bias voltages up to $\unit[-550]{V}$ are filtered and switched on-module. A bPOL12V-based point-of-load DC-DC converter \cite{bPOL12Vdatasheet} steps down an incoming $\unit[11]{V}$ line to $\unit[1.5]{V}$ for ABCStar and HCCStar, while a linear regulator supplies $\unit[1.4]{V}$ and $\unit[3.3]{V}$ to AMACStar (Figure~\ref{fig:powerflow}, bottom).

Each stave and petal accommodates modules on both sides, terminated by an End-of-Substructure (EoS) card. The EoS combines the module data links into optical links via lpGBT and VTRx+ \cite{lpgbtvtrx}, powered by bPOL12V and bPOL2V5 converters providing $\unit[2.5]{V}$ and $\unit[1.2]{V}$ (Figure~\ref{fig:powerflow}, top). Intermediate DC-DC converters located at larger radii step down $\unit[48]{V} \to \unit[11]{V}$, limiting cabling losses for the $\unit[5--10]{A}$ stave / petal current over $\unit[\sim 15]{m}$ instead of $\unit[>50]{m}$. The $\unit[48]{V}$ supply originates from commercial units in external service caverns.

\begin{figure}[h]
  \centering
  \includegraphics[width=0.4\textwidth]{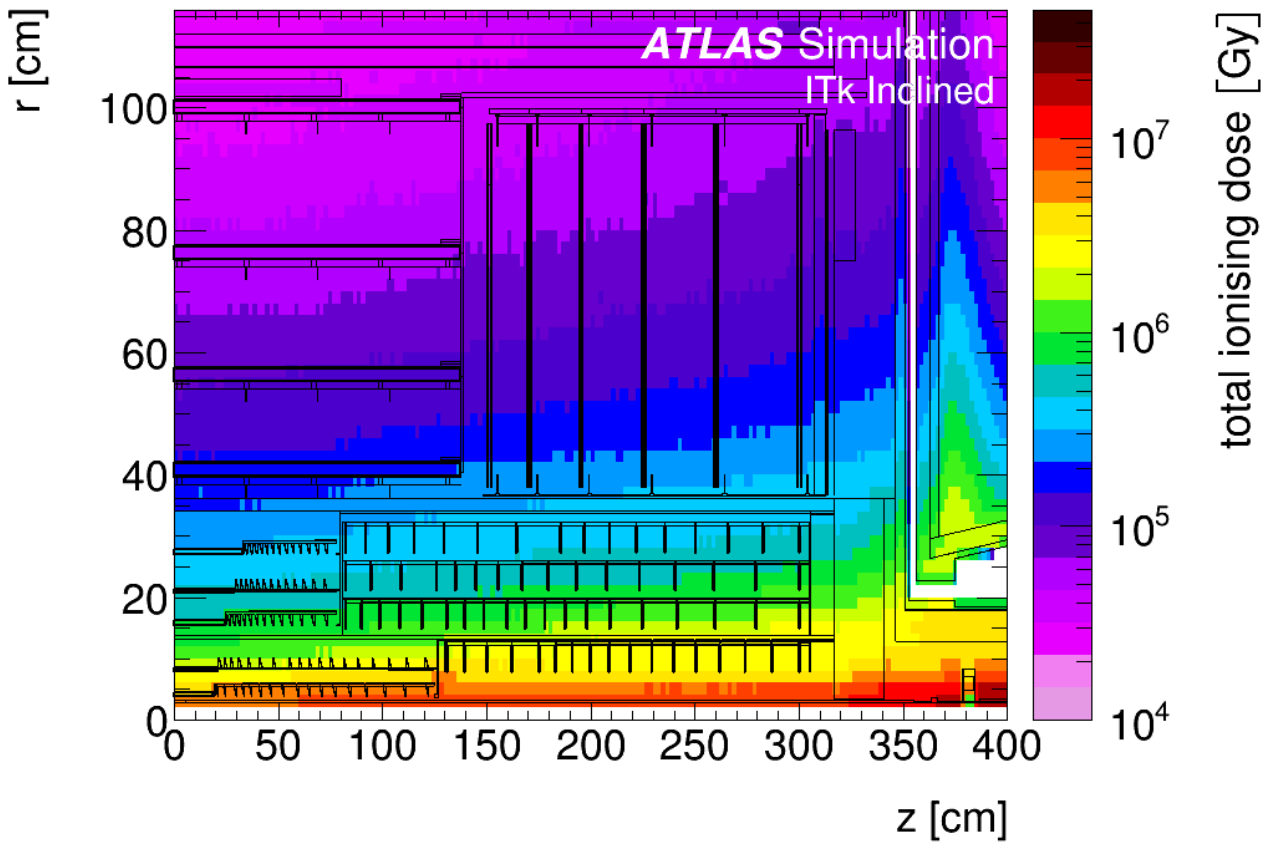}
  \caption{Expected ionizing radiation dose distribution in the ATLAS ITk detector volume.\cite{ITkStripTDR} }
  \label{fig:radiation}
\end{figure}

Radiation hardness constraints are most stringent within the tracking volume at small radii $r$ and large $|z|$. Between $r \approx \unit[40]{cm}$ and $\unit[100]{cm}$ ($|z| < \unit[\sim 300]{cm}$), the expected total ionizing dose (TID) reaches $\unit[5--50]{Mrad}$ (Figure~\ref{fig:radiation}).

\section{Discovery of Sudden Device Failure}

Earlier irradiation campaigns focused primarily on validating end-of-life signal-to-noise performance rather than long-term operational stability. Full-module irradiation with representative mixed fields resulted in activation levels of $\unit[100--500]{\mu Sv/h}$, severely limiting handling. To compress a 10-year lifetime into weeks, extremely high particle fluxes were used, subjecting ASICs to conditions beyond design specifications. Alternatively, campaigns decoupled sensor displacement damage (neutrons) from ASIC ionizing damage (X-rays); here, bPOL12V was omitted based on separate CERN-ESE qualification \cite{bPOL12Vdatasheet}. Neither approach was sensitive to the latent failure mode described below.

In June 2025, fully assembled petals and staves were irradiated using a ${}^{60}\mathrm{Co}$ gamma source to evaluate thermo-mechanical stress in the module stack, which had previously caused sensor cracking at $\unit[-35]{^\circ C}$ \cite{sensorcracking}. This campaign allowed the first multi-module thermal cycling of non-activated, irradiated assemblies. The schedule comprised thermal cycles between $\unit[+20]{^\circ C}$ and $\unit[-35]{^\circ C}$ down to $\unit[-70]{^\circ C}$, interleaved with dwell times of $\unit[30]{min}$ to several hours during which bPOL12V was disabled while maintaining the $\unit[11]{V}$ input for AMACStar telemetry.

\begin{figure}[h]
  \centering
  \begin{subfigure}[c]{0.45\textwidth}
    \centering
    \includegraphics[width=0.9\textwidth]{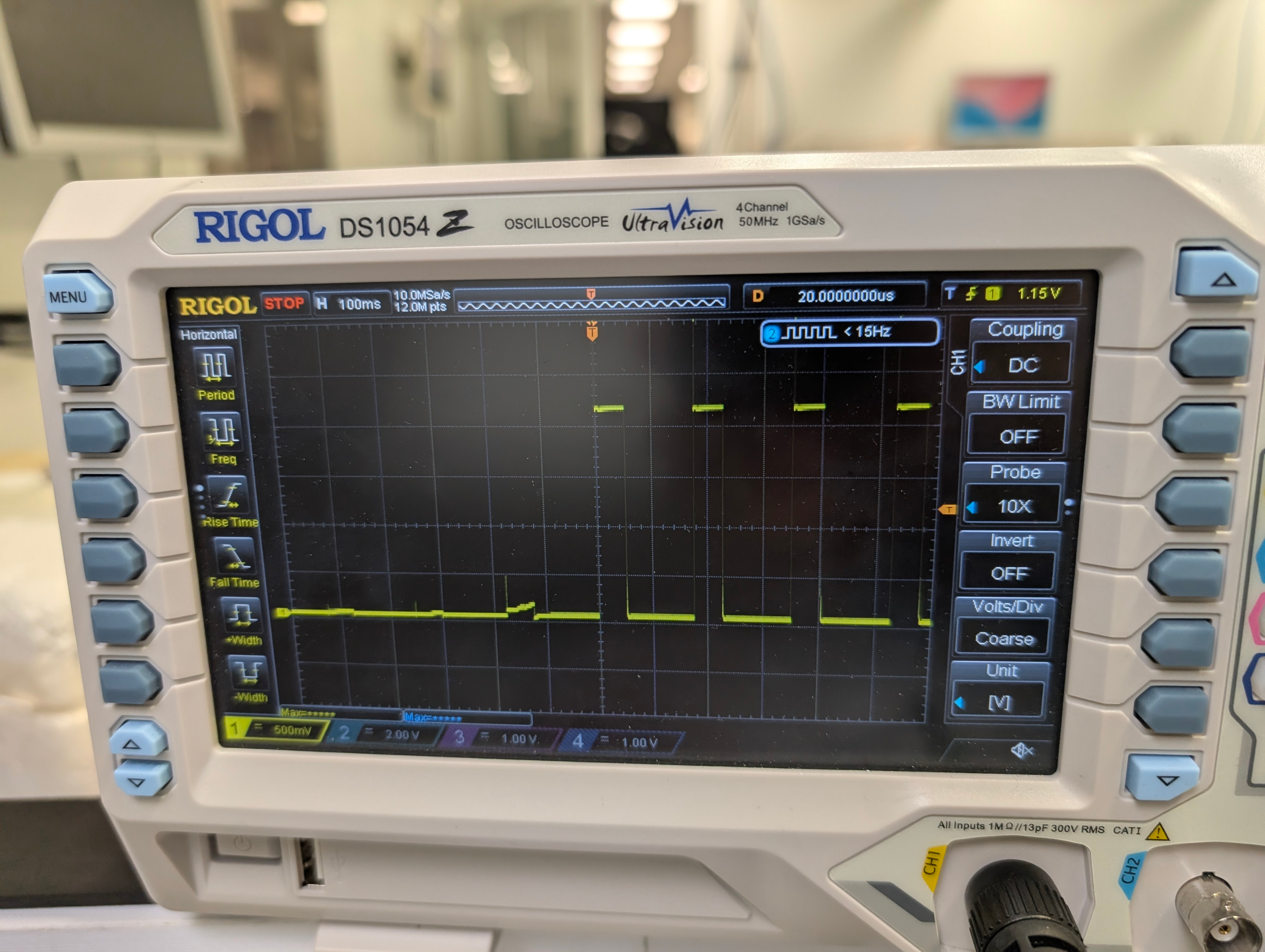}
    \caption{Oscilloscope trace of the first observed failure of bPOL12V. Output voltage pulsing between $\unit[>2]{V}$ and $\unit[0]{V}$, where it should be stable $\unit[1.5]{V}$.}
    \label{fig:scope1}
  \end{subfigure}
  \hfill
  \begin{subfigure}[c]{0.5\textwidth}
    \centering
  \includegraphics[width=0.9\textwidth]{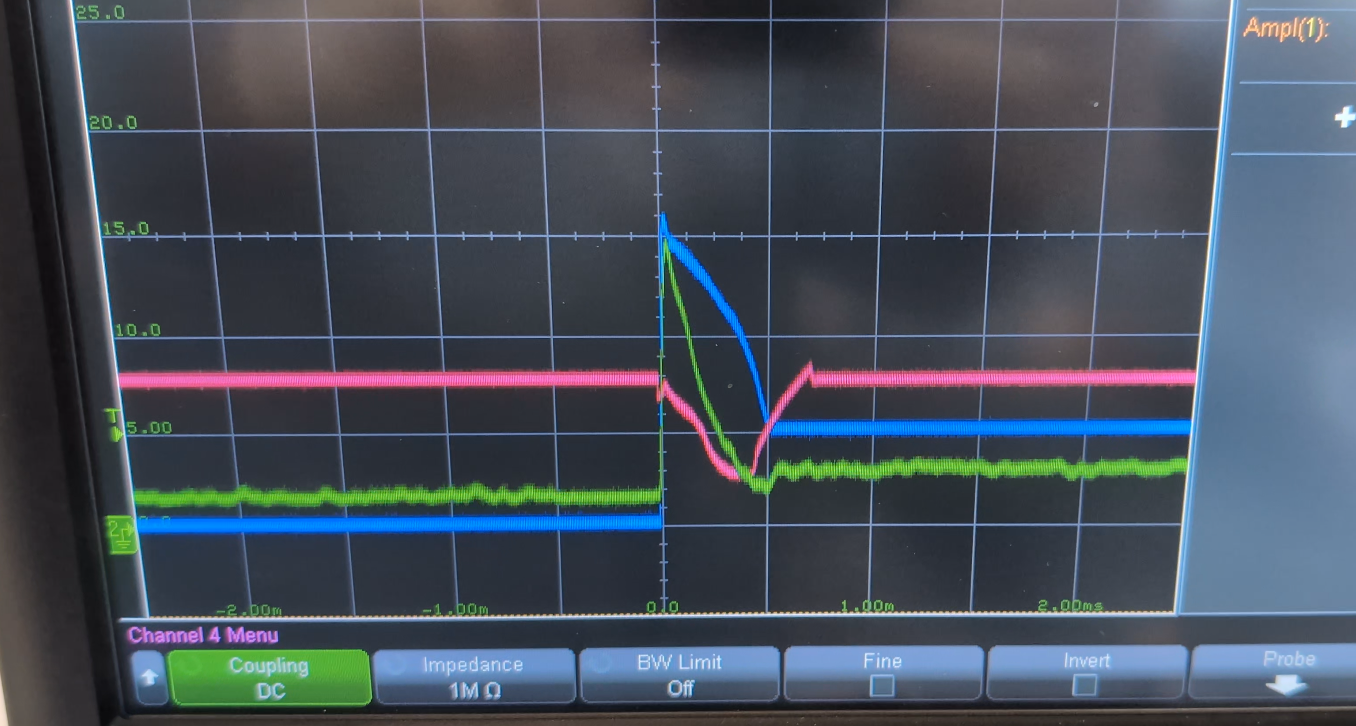}
  \caption{Oscilloscope traces of a failing bPOL12V. Input voltage in magenta, showing a dip from $\unit[11]{V}$ down to $\unit[5]{V}$ right at the time where the bPOL12V is enabled. At the same time the output voltage in blue spikes to $\unit[6]{V}$ and settles at $\unit[2]{V}$. Together with the spike in output voltage and the dip in the input voltage, the current of the stave peaks at $\unit[15]{A}$, where as only $\unit[1]{A}$ during this stage of powering was expected.}
  \label{fig:scope2}
  \end{subfigure}
  \caption{Oscilloscope captures during early bPOL12V failure investigation.}
  \label{fig:scope12}
\end{figure}

During the fourth cycle of the first petal under cold conditions ($\unit[-35]{^\circ C}$), communication failed. The module exhibited elevated, unstable current draw. Oscilloscope measurements revealed bPOL12V damage, with output voltages exceeding $\unit[2]{V}$ instead of the nominal $\unit[1.5]{V}$ (Figure~\ref{fig:scope1}).  At this point $\unit[80]{\%}$ of bPOL12V on modules had failed.  Analysis showed front-end failures originating as early as the second cycle. Instrumented testing on a parallel stave ruled out external overloads, capturing transient bPOL12V output spikes up to $\unit[6]{V}$ (Figure~\ref{fig:scope2}). The failure was independently reproduced across two laboratories on two petals and one stave.

\begin{figure}[h]
  \centering
  \begin{subfigure}[c]{0.4\textwidth}
    \centering
    \includegraphics[width=0.9\textwidth]{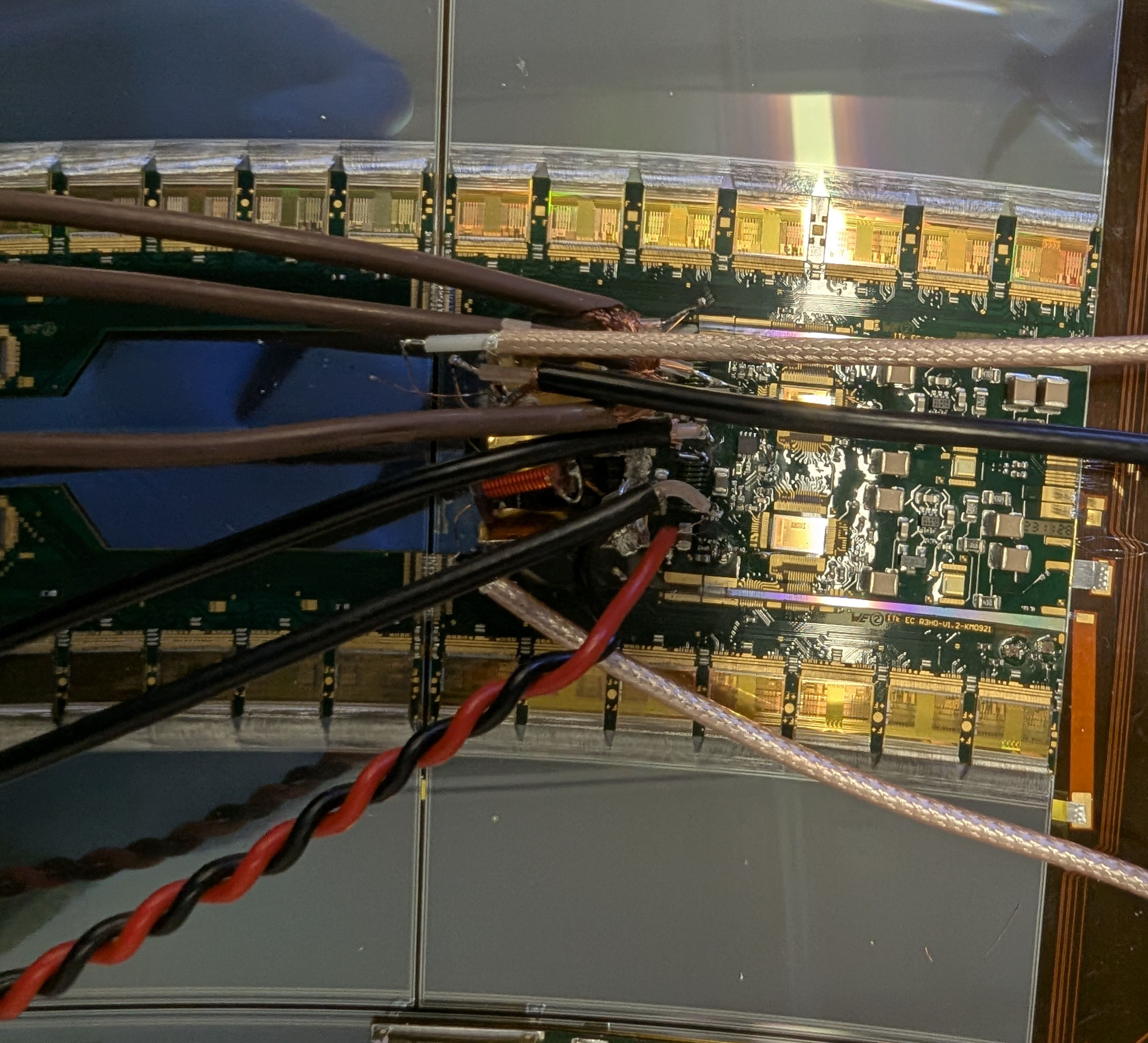}
    \caption{Photograph of the dense probe-wire attachment needed to probe the relevant signals from bPOL12V and determine what is failing.}
    \label{fig:wires}
  \end{subfigure}
  \hfill
  \begin{subfigure}[c]{0.58\textwidth}
    \centering
    \includegraphics[width=0.9\textwidth]{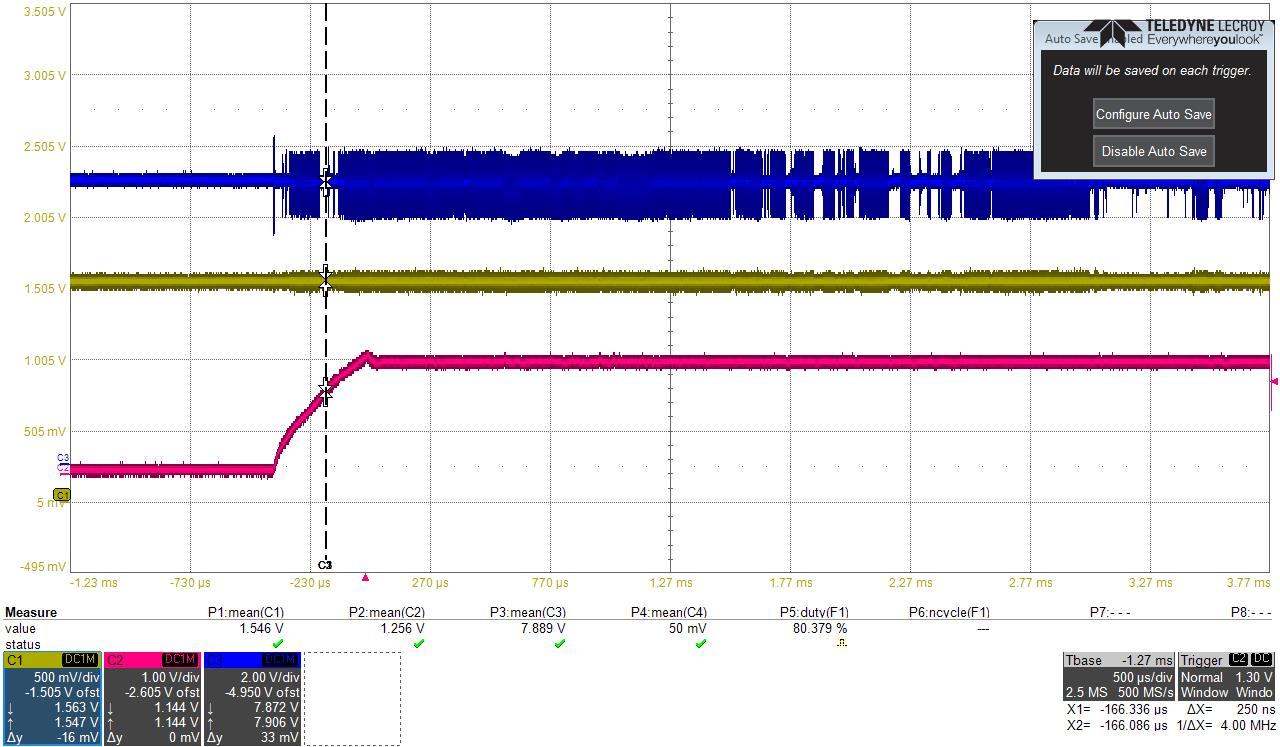}
    \caption{Oscilloscope capture of the enable process of a partially failing bPOL12V. Magenta is showing the normal output voltage behavior with a rise slightly overshooting the $\unit[1.5]{V}$ before settling on the nominal voltage. Blue  shows the input voltage of between the pi-filter and bPOL12V. The wide band of high-frequency fluctuations is caused by short periods of cross-conduction, pulling the voltage down, visually amplified by an intentional impedance mismatch of the probing wire, causing ringing.  The yellow line is showing the input voltage to AMACStar, helping us understand that the misbehavior of bPOL12V is not caused by an inconsistent enable signal.}
    \label{fig:scope3}
  \end{subfigure}
  \caption{Detailed probing required to understand how the failure of bPOL12V manifests.}
\end{figure}

\begin{figure}[h]
  \centering
  \begin{subfigure}[c]{0.32\textwidth}
    \centering
    \includegraphics[width=0.9\textwidth]{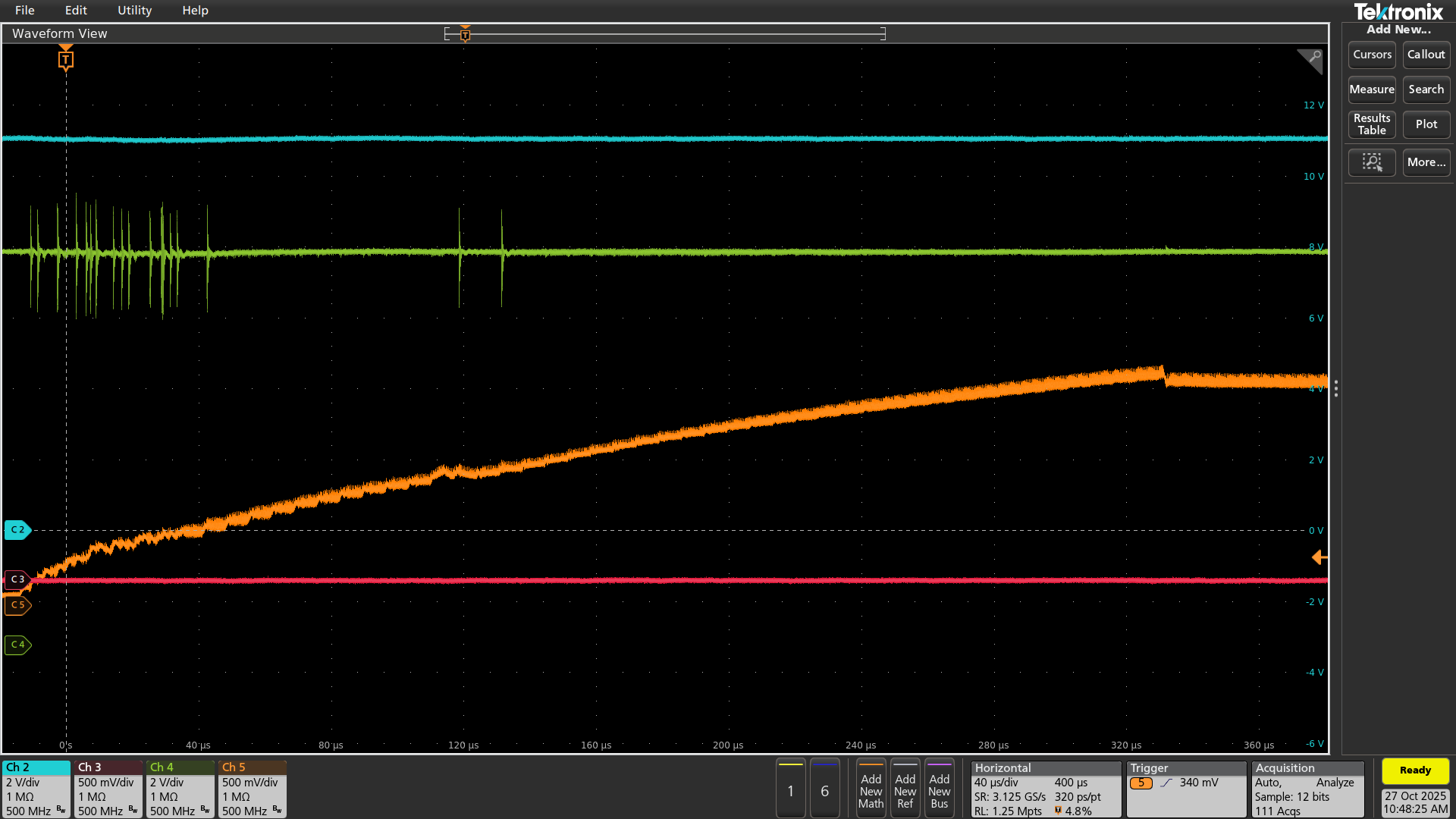}
    \caption{Starting condition. Some cross-conduction already visible.}
  \end{subfigure}
  \hfill
  \begin{subfigure}[c]{0.32\textwidth}
    \centering
    \includegraphics[width=0.9\textwidth]{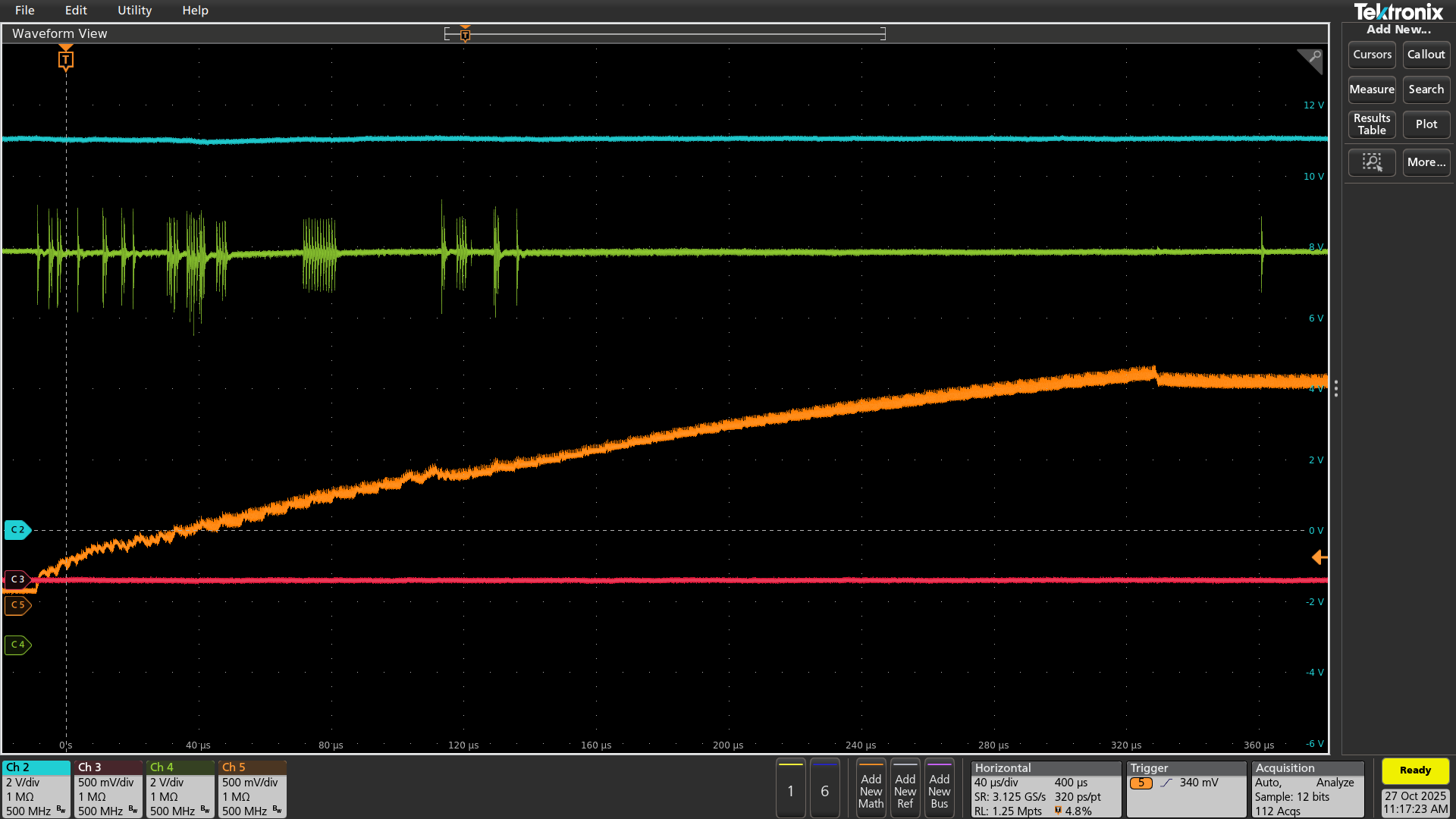}
    \caption{Second enable after $\unit[30]{min}$ powered, disabled and cold. More cross-conduction visible.}
  \end{subfigure}
  \hfill
  \begin{subfigure}[c]{0.32\textwidth}
    \centering
    \includegraphics[width=0.9\textwidth]{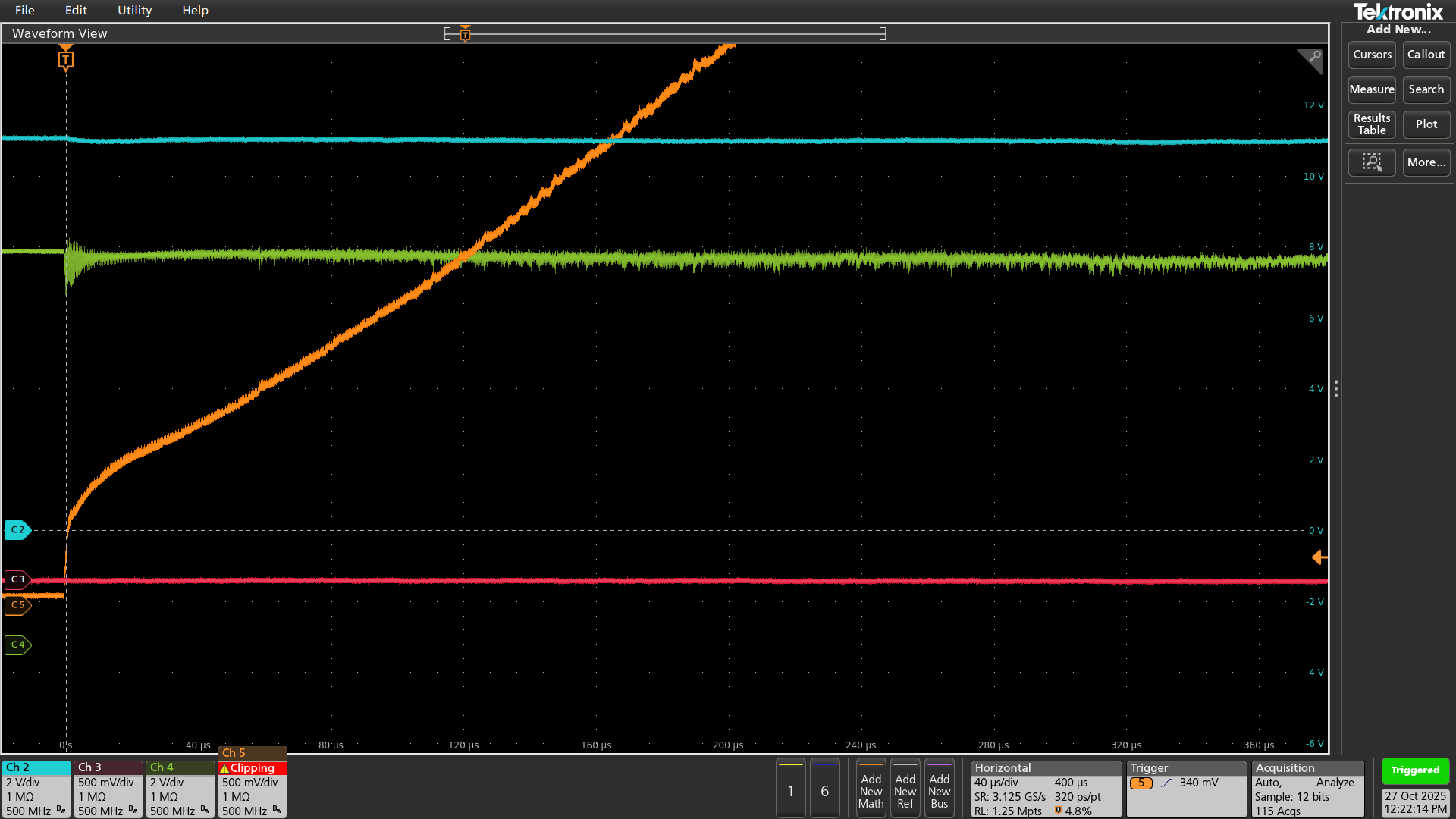}
    \caption{Third enable after $\unit[60]{min}$ powered, disabled and cold. Fails to regulate output voltage.}
  \end{subfigure}
  \hfill
  \caption{Oscilloscope captures showing the progress of the damage with increasing dwell time cold, powered but disabled, after irradiation.  With the cyan trace showing the input voltage at the entrance of the powerboard, the orange trace the output voltage and green the input voltage between pi-filter and bPOL12V. The ringing on the green trace is amplified by intentional impedance mismatch the pickup cable; the ringing originates from the extremely fast dips caused by short periods of cross-conduction.}
  \label{fig:scope4}
\end{figure}

Subsequent investigations, together with CERN-ESE, using probe-wires on converters (Figure~\ref{fig:wires}) identified cross-conduction: simultaneous conduction of the high-side and low-side power MOSFETs produced large current transients and input rail dips (Figure~\ref{fig:scope3}). Crucially, degradation did not track the cycle count. Instead, it progressed with the cumulative dwell time the irradiated converter spent disabled, cold and biased at $\unit[11]V$ (Figure~\ref{fig:scope4}).

\section{Mitigation Strategies}

\begin{figure}[h]
  \centering
  \includegraphics[width=0.7\textwidth]{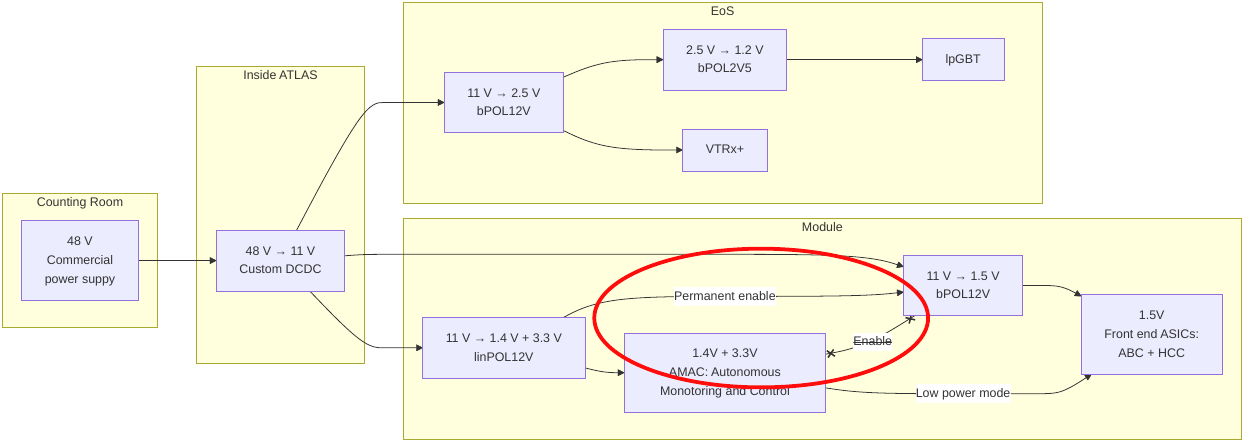}
  \caption{Schematic overview the updated powering chain for the ATLAS ITk strip detector after mitigation of the bPOL12V failure mechanism.}
  \label{fig:powerflow2}
\end{figure}

Because degradation is governed by the time spent in the biased-yet-disabled state, mitigations focus on eliminating this condition. Hard-wiring the bPOL12V enable pin directly to the linPOL12V $\unit[1.4]{V}$ linear regulator rail ensures autonomous turn-on with the $\unit[11]{V}$ supply, bypassing software control (Figure~\ref{fig:powerflow2}). A brief transient stress remains due to internal ASIC thresholds: internal regulators engage at an input of $\unit[4.9]{V}$, while switching only starts above $\unit[5.3]{V}$ (with an equivalent window between $\unit[5.0]{V}$ and $\unit[4.3]{V}$ at power-down).

On the EoS, bPOL12V converters use a resistive divider configured to enable at $\unit[9]{V}$. While free from static dwell in the disabled state, they were exposed to prolonged ramping through the $\unit[4.3--9.0]{V}$ threshold. To address this, the slew rate of the intermediate $\unit[48]{V} \to \unit[11]{V}$ converters was increased, reducing EoS ramp exposure from $\unit[20]{ms}$ to $\unit[4]{ms}$, and module-level exposure from $\unit[9]{ms}$ to $\unit[0.48]{ms}$ per cycle. From time-to-failure studies, it was found that an estimated $\unit[1]{\%}$ of bPOL12V units fail after $\unit[\sim 1]{min}$ of cumulative stress time. This still allows thousands of cycles before exceeding a $\unit[1]{\%}$ failure rate. Because unirradiated devices are immune and most cycles occur during pre-beam commissioning, this lifetime limitation is considered acceptable.

\section{Additional Observations Regarding bPOL12V Behavior}

Additional post-irradiation phenomena were identified:
\begin{itemize}
    \item \textbf{Bandgap Reference Drift:} The internal bandgap reference drifts excessively when irradiated at elevated temperatures. However, operating ITk at temperatures below $\unit[0]{^\circ C}$ prevents this excessive drift.
    \item \textbf{High-Side Duty-Cycle Limitation:} Some converters restricted the high-side on-time, limiting output voltage. This effect anneals rapidly at room temperature and is mitigated by the low module operating voltage ($\unit[1.5]{V}$).
    \item \textbf{Power-Down Rebound:} Under light loads, slow output discharge during power-down can trigger high-side MOSFET re-conduction, producing voltage spikes. To protect lightly loaded EoS converters, a $\unit[1]{W}$ dummy load resistor was added. Front-end module loads are inherently high enough to suppress this effect.
\end{itemize}

\section{System-Level Side Effects of Implemented Mitigations}

The mitigations introduced secondary operational constraints:

Simultaneous autonomous turn-on of all module converters increases inrush currents, though validation confirmed the distribution network operates within specification. During pre-installation QA without cooling, concurrent turn-on reduces the permissible operating window before thermal limits are reached; however, single-cycle functional tests remain feasible.

The revised startup sequence also produced configuration deadlocks due to uninitialized states in AMACStar and HCCStar. On certain petals, an unclocked HCCStar awaiting a clock from an adjacent HCCStar held the AMACStar communication reset low, blocking startup. This was resolved by disconnecting the redundant communication reset trace on the secondary HCCStar.

Finally, an inter-module hard-reset mechanism originally disabled the linear regulator of an adjacent module to force a full bPOL12V shutdown. With bPOL12V enable tied to the $\unit[1.4]{V}$ rail, internal AMACStar ESD protection diodes clamp this rail to $\unit[\sim 0.6]{V}$ via sensing lines, which is sufficient to keep bPOL12V active. While this prevents the converter from entering the critical disabled-yet-powered state, it impairs isolated module resets. If required, full stave/petal power cycling will be used instead.

\section{Status of Redesigned bPOL12V Revision}

A revised version of bPOL12V, bPOL12V\_FX1, was developed and produced within one year of discovery. However, to preserve the ATLAS schedule, module assembly continued with the implemented mitigations. Consequently, approximately two-thirds of the module converters are already assembled, leaving one-third eligible for the revised ASIC. For the EoS cards, 1200 of 1900 units remain to be assembled and could integrate the redesign. The formal adoption of the revised ASIC remains under evaluation.


\end{document}